\documentclass[sigconf]{acmart}
\AtBeginDocument{%
  }
\setcopyright{acmlicensed}
\copyrightyear{2026}
\acmYear{2026}
\acmDOI{XXXXXXX.XXXXXXX}
\acmConference[Agent4IR '26]{AI Agent for Information Retrieval Workshop at KDD 2026}{August 9--13, 2026}{Jeju, Korea}
\acmISBN{978-1-XXXX-XXXX-X/2026/08}
\usepackage{float}   
\usepackage{array}   
\begin{document}
\title[Compile-on-Read or Compile-on-Write?]{Compile-on-Read or Compile-on-Write? A Hybrid Context Graph for Agentic Retrieval}
\author{Arun Menon}
\email{arumenon@paypal.com}
\affiliation{%
  \institution{PayPal Artificial Intelligence}
  \city{Bengaluru}
  \country{India}
}
\author{Jitesh Chandra Mishra}
\email{jimishra@paypal.com}
\affiliation{%
  \institution{PayPal Artificial Intelligence}
  \city{Bengaluru}
  \country{India}
}
\author{Himanshu Gupta}
\email{himansgupta@paypal.com}
\affiliation{%
  \institution{PayPal Artificial Intelligence}
  \city{Bengaluru}
  \country{India}
}
%
\renewcommand{\shortauthors}{Menon, Mishra and Gupta}
\begin{abstract}
AI agents increasingly rely on long-lived memory infrastructure to maintain context across sessions, tools, and users. Two architectural patterns dominate this design space for agentic information retrieval: \textit{compile-on-write} systems that pre-synthesize knowledge as it arrives, and \textit{compile-on-read} systems that preserve raw events and synthesize only at retrieval time. The former supports fast, browsable retrieval but necessarily reflects editorial choices and can obscure contradictions; the latter preserves source fidelity but forces each query to reconstruct context from scratch. We argue that, for agentic IR, these are not alternatives but layers. We present Engram, a context graph deployed in PayPal's agent platform that combines an immutable event ledger with a regenerable, provenance-annotated graph projection. The paper's primary contribution is a hybrid memory architecture for agentic IR that separates immutable event capture from regenerable graph projection; two supporting contributions are a provenance-preserving graph schema in which derived memories remain structurally linked to source events, and a contradiction-aware retrieval substrate that preserves incompatible beliefs instead of reconciling them during synthesis. We argue that this layered design supports agentic retrieval scenarios where auditability, source fidelity, and disagreement preservation are more important than producing a single reconciled memory summary.
\end{abstract}
\maketitle
\section{Introduction}
Production AI agents need memory infrastructure, and two architectural patterns dominate current systems. \textbf{Compile-on-write} systems synthesize knowledge as it arrives, producing a curated artifact that is fast to read but necessarily reflects editorial choices about what to keep, merge, or omit. \textbf{Compile-on-read} systems preserve raw events faithfully and synthesize on demand, but force each retrieval to reconstruct context from scratch. Each pattern preserves something the other loses. In agentic IR, this tradeoff appears directly at retrieval time: the system must return compact, ranked context while preserving enough source lineage for the agent, operator, or end user to trust the result.
We argue these are not alternatives but layers. For agentic information retrieval, the right architecture keeps an immutable event ledger as ground truth while treating the readable graph as a derived, regenerable projection. In this design, synthesis is useful but never authoritative: if the projection is wrong, the operator appends a correction or retraction event to the ledger and regenerates the projection rather than patching the synthesized view directly. The motivating case is concrete and is best understood as a retrieval failure mode. When engineering tells the project tracker ``twelve weeks'' and sales tells the customer ``eight weeks,'' a compile-on-write memory tends to collapse the disagreement into a single synthesized estimate. The gap between those two statements is the information leadership most needs to inspect, and a retrieval system that returns only the reconciled estimate has erased the most operationally relevant signal in its index.
This paper presents \textbf{Engram}, a context graph deployed in PayPal's agent platform that implements this layered design. Engram combines an immutable event ledger with a query-optimized graph projection, uses staged asynchronous consumers to separate structural from interpretive synthesis, preserves provenance as graph structure, and represents conflicting beliefs explicitly rather than collapsing them into a single summary. Retrieval is system-owned: callers provide a natural-language query and session context, and the system infers intent, selects seeds, and assembles a bounded subgraph while surfacing provenance and retrieval metadata in the response.
Our contributions are organized around one primary claim and two supporting claims. The \textbf{primary contribution} is a hybrid memory architecture for agentic IR that separates immutable event capture from regenerable graph projection. \textbf{Supporting contribution 1:} a provenance-preserving graph schema in which derived memories remain structurally linked to source events and are traversable by the same retrieval machinery used for task-relevant context. \textbf{Supporting contribution 2:} a contradiction-aware retrieval substrate that preserves incompatible beliefs as first-class structure rather than reconciling them during synthesis. Staged projection, intent-weighted retrieval, deployment lessons, and a cross-system evaluation on the \textit{Memory Retention Pack} benchmark are reported in support of these claims rather than as separate contributions.
\section{Related Work}
Production agent loops that interleave reasoning and acting~\cite{yao2023react} generate event traces that memory systems must capture, index, and resurface as task-relevant context. Early agent-memory designs organized this state through OS-inspired hierarchies, as in MemGPT~\cite{packer2023memgpt}; more recent systems increasingly adopt graph-based representations to capture relational context across sessions and tools. Systems such as Mem0~\cite{xu2025mem0}, Zep/Graphiti~\cite{rasmussen2025zep}, LangMem~\cite{langchain2024langmem}, A-MEM~\cite{mei2025amem}, HippoRAG~\cite{gutierrez2024hipporag}, and graph-based retrieval frameworks illustrate the shift away from flat memory stores toward structured retrieval over entities, events, and relationships~\cite{jiang2026magma}. \textit{Engram differs} by treating the graph projection as event-driven and disposable: it is continuously rebuilt from an immutable ledger rather than mutated in place or constructed offline from a static corpus, as in Microsoft GraphRAG~\cite{edge2024graphrag}.
A separate line of work in retrieval-augmented generation~\cite{lewis2020rag} and grounded generation emphasizes source attribution and citation~\cite{gao2023rarr}. In most of these systems, attribution appears at response time as appended evidence rather than as a structural property of the retrieval substrate itself. \textit{Engram differs} by treating provenance as part of the graph: derived and synthesized nodes remain connected to the source events that produced them through edges that are traversed by the same retrieval machinery used for task-relevant context, so attribution is a property of the index rather than a generation-time annotation.
Finally, our design is informed by work on Complementary Learning Systems~\cite{mcclelland1995cls, kumaran2016cls} and forgetting in cognitive science~\cite{ebbinghaus1885memory, murre2015ebbinghaus}, which motivate the separation between fast event capture and slower consolidation, as well as decay-sensitive retrieval. \textit{Engram differs} from work that frames such systems as cognitive models: we use these theories as engineering guidance rather than as a claim of cognitive equivalence~\cite{sumers2024cognitive}.
\section{Engram Architecture}
\subsection{Dual-Store Design}
\begin{figure*}[t]
  \centering
  \includegraphics[width=0.95\textwidth]{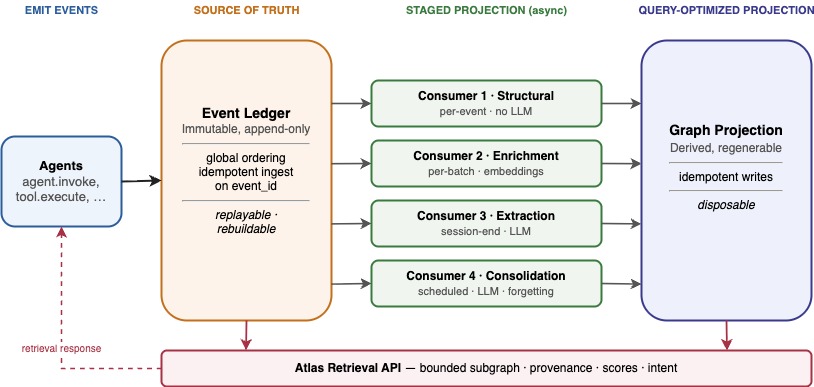}
  \caption{Engram's dual-store architecture and staged projection pipeline. Events emitted by agents are appended to an immutable event ledger; four asynchronous consumers project structured data into a regenerable graph projection; the Atlas retrieval API returns bounded, provenance-annotated subgraphs to agents.}
  \Description{Block diagram showing four columns. From left to right: an Agents block emits events into a central Event Ledger labeled Source of Truth. Four Consumer blocks (Structural, Enrichment, Extraction, Consolidation) read from the ledger and write into a Graph Projection labeled Query-Optimized Projection. The Atlas Retrieval API at the bottom reads from both stores and returns retrieval responses back to the Agents.}
  \label{fig:architecture}
\end{figure*}

Engram separates the \textbf{event ledger} from the \textbf{query-optimized graph projection} (Figure~\ref{fig:architecture}). The event ledger is the source-of-truth store: events are ingested with global ordering, and idempotent ingestion is enforced by deduplicating on \texttt{event\_id}. The graph projection is the derived, query-optimized store with idempotent (MERGE-style) writes. The asymmetry is intentional: the ledger is authoritative and can replay every event that produced the current graph state; the projection is disposable and rebuildable. This separation makes the projection operationally disposable: schema changes, projection bugs, and reprocessing are handled by replaying immutable events rather than editing graph state in place, following the event-sourced and Kappa-style data architectures common in streaming systems~\cite{kreps2014lambda}.
Each event includes a stable identifier, type, timestamp, session and agent identifiers, tracing metadata, and a payload reference. Event types follow a dot-namespaced convention (for example, \texttt{agent.invoke} and \texttt{tool.execute}) inspired by OpenTelemetry semantic conventions~\cite{otel2024semconv} to support filtering and cross-system tracing.
\subsection{Four-Stage Projection Pipeline}
Four consumer groups read from the ledger and project into the graph at different cadences and cost profiles (Table~\ref{tab:consumers}).
\begin{table}[t]
  \caption{The four projection consumers, their triggers, model use, and outputs.}
  \label{tab:consumers}
  \begin{tabular}{@{}llll@{}}
    \toprule
    \textbf{Consumer} & \textbf{Trigger} & \textbf{LLM} & \textbf{Output} \\
    \midrule
    1.~Structural        & Per-event      & No  & Event nodes; FOLLOWS, CAUSED\_BY \\
    2.~Enrichment        & Per-batch      & Emb.& SIMILAR\_TO, REFERENCES \\
    3.~Extraction        & Session end    & Yes & Preference, Skill, Belief, Goal \\
    4.~Consolidation     & Scheduled      & Yes & Summary, BehavioralPattern \\
    \bottomrule
  \end{tabular}
\end{table}
The staging is the key engineering choice. Structural projection runs at event time and requires no model inference, keeping the hot path lightweight. Semantic enrichment is amortized in batches. Interpretive extraction runs only at session boundaries, where a coherent span of events is available. Consolidation runs on a slower cadence to summarize, detect patterns, and enforce forgetting; hierarchical summarization in this stage follows the spirit of RAPTOR~\cite{sarthi2024raptor}, but runs continuously over a streaming event ledger and writes summary nodes back into the same provenance graph rather than constructing an offline tree over a static corpus. This separation keeps recent events immediately available for retrieval while bounding the cost of higher-level synthesis.
\subsection{Graph Schema and Provenance}
\begin{figure}[t]
  \centering
  \includegraphics[width=\linewidth]{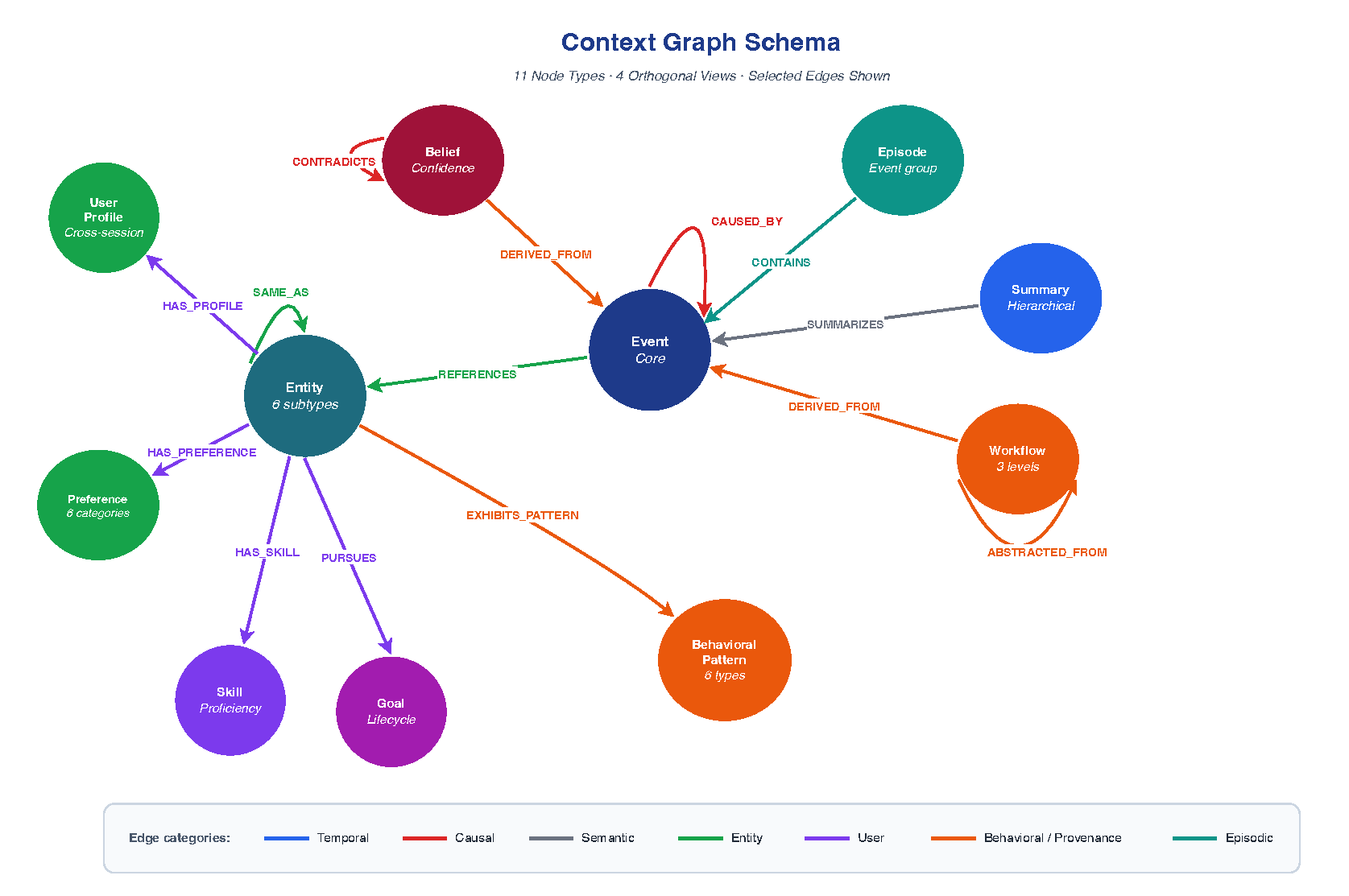}
  \caption{Engram's context graph schema: 11 node types and 20 edge types, organized into four orthogonal views (temporal, causal, semantic, entity) plus user-modeling and behavioral edges. Every derived node carries \texttt{DERIVED\_FROM} edges back to source \texttt{Event} nodes (omitted here for clarity); conflicting beliefs are connected by \texttt{CONTRADICTS} rather than reconciled.}
  \Description{A graph diagram titled Context Graph Schema. Eleven node types (Event, Entity, Summary, UserProfile, Preference, Skill, Workflow, BehavioralPattern, Belief, Goal, Episode) are connected by labeled edges including FOLLOWS, CAUSED_BY, SIMILAR_TO, REFERENCES, SUMMARIZES, SAME_AS, HAS_PROFILE, HAS_PREFERENCE, HAS_SKILL, EXHIBITS_PATTERN, ABSTRACTED_FROM, CONTRADICTS, SUPERSEDES, and PURSUES. A legend at the bottom maps edge colors to six categories: Temporal, Causal, Semantic, Entity, User, and Behavioral.}
  \label{fig:schema}
\end{figure}

The graph contains event, entity, summary, user, belief, goal, and episode structures connected by temporal, semantic, user-modeling, epistemic, and provenance edges (Figure~\ref{fig:schema}). Two schema choices matter most for this paper: every synthesized node remains linked to its source events through provenance edges, and conflicting beliefs are represented explicitly through contradiction and supersession relationships rather than merged away.
Provenance is structural in Engram. Derived nodes are connected to the events that produced them through \texttt{DERIVED\_FROM} edges, and summaries are linked to the events or lower-level summaries they compress. Because provenance is embedded in the graph rather than attached post hoc, the same retrieval machinery can navigate both task-relevant context and its lineage. The model is designed to align with the W3C PROV data model~\cite{w3c2013prov} and to support auditability goals relevant to AI management-system frameworks such as ISO/IEC~42001~\cite{iso42001}.
A dedicated personalization layer derives user-level context---preferences, skills, interests, and recurring behavioral patterns---from agent interaction history and links it across sessions to a resolved user identity. Privacy controls operate at the boundary of personally identifiable information rather than at the level of derived patterns: sensitive elements such as card numbers, email addresses, government identifiers, telephone numbers, and account identifiers are masked with typed tokens at ingest, so the immutable event ledger does not retain raw personal data. Engram does not ingest transaction or payment records. User-scoped nodes (such as \texttt{UserProfile}, \texttt{Preference}, and \texttt{Skill}) carry consent references and are exportable on request; on a data-subject deletion request, the link between the user identity and the derived nodes is severed via a tombstone event, after which the nodes persist only as anonymized patterns disconnected from any identifier. This design aligns with the data-minimization principles of frameworks such as GDPR~\cite{eu2016gdpr} and CCPA~\cite{ccpa2018} while preserving the cross-session learning that motivates the personalization layer itself.
Retrieval responses follow an \textit{Atlas pattern} in which each returned node includes node type, attributes, provenance metadata, scores, and a retrieval reason. The response also exposes query-level metadata such as inferred intent, seed strategy, and scoring weights. This increases response size, but this overhead is a deliberate tradeoff: it makes the retrieval process inspectable and auditable.
\subsection{Contradiction Modeling}
\begin{figure}[t]
  \centering
  \includegraphics[width=\linewidth]{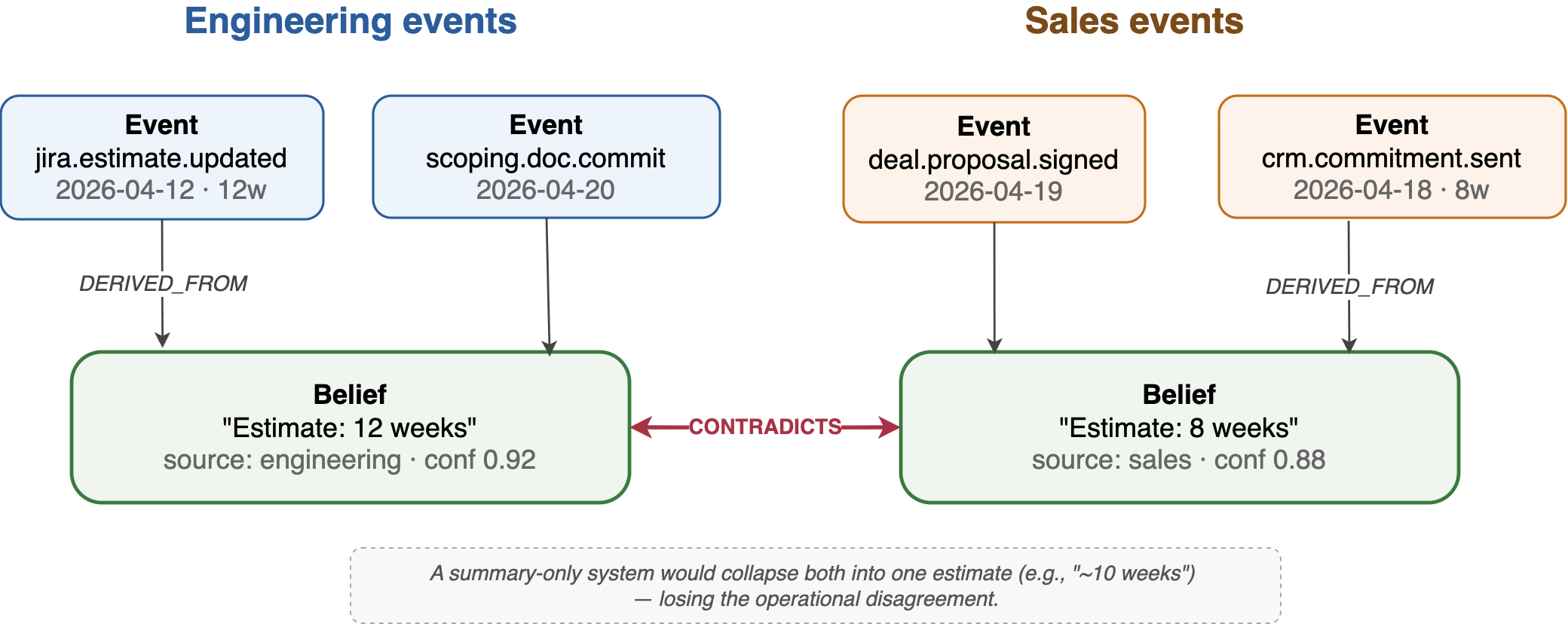}
  \caption{Contradiction modeling preserves disagreement as graph structure. Two \texttt{Belief} nodes carrying \texttt{DERIVED\_FROM} edges to their respective source \texttt{Event} nodes are linked by a \texttt{CONTRADICTS} edge; resolution adds a \texttt{SUPERSEDES} edge from the higher-confidence belief to the lower (omitted for clarity), and both remain queryable. A summary-only memory would collapse both beliefs into a single estimate, erasing the disagreement.}
  \Description{Two columns of source events. The left column shows engineering events such as a Jira estimate update and a scoping commit. The right column shows sales events such as a CRM commitment and a deal proposal. Below, two Belief nodes labeled Estimate 12 weeks and Estimate 8 weeks each connect upward to their respective source events via DERIVED_FROM edges. A bidirectional CONTRADICTS edge connects the two Belief nodes. A footnote at the bottom notes that a summary-only system would collapse both beliefs into a single estimate.}
  \label{fig:contradiction}
\end{figure}

Engram treats contradictions as graph structure rather than synthesis residue (Figure~\ref{fig:contradiction}), in contrast to LLM-side approaches that detect self-contradictions at generation time~\cite{mundler2024selfcontra}. If extraction yields two incompatible beliefs, the system preserves both and connects them with a \texttt{CONTRADICTS} edge rather than reconciling them into a single statement. In the current MVP, contradiction candidates are identified during session extraction (Consumer~3) using schema-aware LLM prompts that compare a newly extracted belief against existing beliefs that share an entity reference, and are validated during scheduled consolidation (Consumer~4). To return to the example from Section~1: an engineering estimate of twelve weeks and a sales commitment of eight weeks remain visible as separate beliefs linked by contradiction. A summary-only system might average these into a vague middle ground, obscuring the disagreement that decision-makers most need to inspect. A \texttt{SUPERSEDES} edge records temporal precedence when later evidence revises an earlier belief, preserving both the current state and the chain that produced it.
\subsection{Intent-Weighted Retrieval}
Engram classifies queries into eight retrieval intents and uses the inferred intent to choose seeds and reweight traversal edges. Table~\ref{tab:intents} lists all eight intents with the seed strategies they activate and the edge types they emphasize during traversal. Multi-intent queries interpolate these weightings. This makes retrieval system-owned: callers provide a natural-language query and context, while the system decides how to traverse and assemble a bounded subgraph. A composite score combining recency with access-dependent stability, importance, embedding-based relevance, and user affinity ranks candidate nodes, in the spirit of the recency-importance-relevance memory stream introduced in Generative Agents~\cite{park2023generative}; the recency term implements the Ebbinghaus formulation $R(t) = e^{-t/S}$~\cite{ebbinghaus1885memory, murre2015ebbinghaus} with $S$ growing on retrieval.
\begin{table}[t]
  \caption{The eight retrieval intents, the seed strategies they dispatch, and the primary edge types they emphasize during traversal. Each intent boosts its primary edges by up to 5$\times$ and modulates secondary edges.}
  \label{tab:intents}
  \small
  \begin{tabular}{@{}lp{2.3cm}p{2.8cm}@{}}
    \toprule
    \textbf{Intent} & \textbf{Seed strategy} & \textbf{Primary edges} \\
    \midrule
    \texttt{why}         & causal roots, recent events     & \texttt{CAUSED\_BY}, \texttt{SIMILAR\_TO} \\
    \texttt{when}        & temporally adjacent events      & \texttt{FOLLOWS}, \texttt{CAUSED\_BY} \\
    \texttt{what}        & task-relevant entities          & \texttt{REFERENCES}, \texttt{SIMILAR\_TO} \\
    \texttt{related}     & similar / connected nodes       & \texttt{SIMILAR\_TO}, \texttt{REFERENCES} \\
    \texttt{who\_is}     & user, profile nodes             & \texttt{HAS\_PROFILE}, \texttt{HAS\_PREFERENCE} \\
    \texttt{how\_does}   & procedural / workflow nodes     & \texttt{ABSTRACTED\_FROM}, \texttt{REFERENCES} \\
    \texttt{personalize} & user, preference, skill nodes   & \texttt{HAS\_PREFERENCE}, \texttt{EXHIBITS\_PATTERN} \\
    \texttt{general}     & recency-weighted recent events  & \texttt{FOLLOWS}, \texttt{REFERENCES} \\
    \bottomrule
  \end{tabular}
\end{table}
\section{Deployment Lessons}
\subsection{Deployment Setting}
Engram is deployed as an internal MVP within PayPal's agent platform and is used by selected developer-assistance and operational-research integrations to inform ongoing evaluation.
\subsection{Latency and Throughput}
The structural projection stage operates on the hot path with low latency, while retrieval returns bounded subgraphs suitable for interactive agent use. In our deployment, intent classification and seed dispatch were negligible relative to graph expansion and composite scoring; the dominant retrieval cost is scoring across candidate nodes. In practice, the staging ensured that event-time writes remained lightweight while higher-cost extraction and consolidation stayed off the agent interaction path.
\subsection{Positive Findings}
\textbf{Provenance substantially improved debugging.} Instead of reconstructing an agent's context from logs after an incident, operators could inspect the seeds, scores, and source lineage attached to the retrieval response itself. Operators used this provenance metadata directly during incident investigation, changing triage from a forensic exercise into a traceable workflow.
\textbf{The staged pipeline proved more important in production than we initially expected.} Keeping structural projection free of embedding and LLM work preserved responsiveness on the hot path, while slower interpretive passes could be tuned independently for cost and quality. We had considered collapsing the asynchronous consumers into a single end-of-session pass; the separation turned out to be load-bearing.
\textbf{Explicit contradiction modeling surfaced disagreements that summary-only memory would likely have hidden.} In practice, surfacing ``source A says X, source B says Y'' was more operationally useful than a single synthesized midpoint, particularly for cross-team workflows where the disagreement itself was the important signal.
\subsection{Unexpected Findings}
An unexpected lesson was that provenance over source events was not sufficient for debugging extracted beliefs: we also needed provenance over the extraction process itself. In response, we began versioning extraction prompts and tagging derived nodes with extraction metadata so that prompt drift across model updates became observable.
A second surprise was that consolidation cadence is a workload assumption, not a default. For agent integrations whose underlying state changes slowly, hours-scale consolidation is appropriate; for integrations whose state changes minute-to-minute, summaries lag observably and we shortened the cadence. The right framing is to pick consolidation cadence to match the half-life of the knowledge being summarized.
\section{Evaluation}
\subsection{Use Case and Agentic Workflow}
\label{sec:use-case}
Long-lived customer-support agents face a structural memory problem: every session generates events that influence the next, but conventional agent memory either loses fidelity (single-pass summarisation collapses preference history) or sacrifices latency (reconstructing context per query is too slow for interactive support). In practice this surfaces as agents re-asking the same merchant the same question, missing previously-stated preferences, or silently reconciling conflicting account states without surfacing them for operator review.
\textbf{Problem statement.} Given an AI support agent that maintains an ongoing relationship with the same merchant across many sessions, design a memory substrate that supports cross-session continuity, evolving preferences, knowledge supersession, and contradiction preservation, while keeping per-query latency low and every retrieved fact traceable to its source event.
\textbf{Use case.} The benchmark evaluates Engram against a single use case: an AI support agent that maintains an ongoing relationship with the same merchant across many sessions and weeks. Each session begins with the agent retrieving prior context---past orders, evolving preferences, account-state changes, prior complaints, and policy actions on the merchant's account---and ends with new events appended back to memory for the next interaction. The session is not the unit of memory; the relationship is. This setting stresses several capabilities that are individually well-understood but difficult to support \emph{together}: multi-session continuity, preference evolution, knowledge update, selective forgetting, contradiction surfacing, abstention, and provenance-grounded reasoning. A memory layer that handles any one in isolation is straightforward; handling them together across a long-lived relationship is what makes this use case worth benchmarking.
\textbf{Agentic workflow.} The end-to-end loop proceeds as follows. (i)~The merchant initiates a session with a natural-language query. (ii)~The support agent issues an Atlas retrieval call to Engram, passing the query and current session metadata. (iii)~Engram infers retrieval intent (\S3.5), assembles a bounded, provenance-annotated subgraph drawn from the merchant's accumulated memory, and returns it. (iv)~The agent reasons over the returned subgraph alongside live tool outputs (order lookup, refund APIs, policy checks). (v)~The agent responds to the merchant. (vi)~The interaction's events are appended to the immutable ledger, where the four-stage projection pipeline (\S3.2) updates the graph asynchronously before the next session. The same loop runs across every session in the merchant's lifetime; Engram is invoked once per turn for retrieval and once per session for ingest.
\textbf{Operationalisation.} We operationalise this use case via the Memory Retention Pack (\S5.2), which simulates a 64-session, 89-day interaction between a support agent and a single merchant. The 106 QA pairs issue the kinds of memory queries the agent would actually make during a late-relationship session with this merchant; the cross-system results in Table~\ref{tab:results} read as the empirical performance of four memory systems backing the same hypothetical agent over the same relationship.
\textbf{Scope.} The benchmark covers one instance of one use-case class. The QA mix is weighted toward \texttt{what}-intent queries (86 of 106); \texttt{when}, \texttt{why}, and identity-style intents are exercised in production but not deeply probed here.
\subsection{Benchmark Setup}
\label{sec:benchmark-setup}
We evaluate Engram on the \textit{Memory Retention Pack}, a cross-system benchmark for memory-lifecycle quality used as the comparison harness across Engram and contemporary baseline memory systems. The Pack is complementary to long-context recall benchmarks such as Needle-In-A-Haystack~\cite{kamradt2023niah} and to chat-memory benchmarks such as LongMemEval~\cite{wu2024longmemeval} and LoCoMo~\cite{maharana2024locomo}: it specifically targets the full memory lifecycle (ingest, store, retrieve, answer) rather than long-context retrieval or open-ended conversational fidelity alone. The benchmark tests six capability dimensions: retrieval and ranking; synthesis and grounding; temporal memory; safety and governance; personalization and identity; and ingestion and storage. The corpus is system-agnostic: identical role/content sessions are fed to each memory system through its own ingestion path, and identical QA queries are issued through each system's retrieval interface, so the same questions are answered against the same input history. Full metric definitions and scoring criteria are provided in Appendix~\ref{app:metrics}.
Table~\ref{tab:corpus} summarises the corpus statistics and the session scenarios covered; of the 106 QA pairs, 41 require synthesis across two or more sessions and 37 require facts older than 14 days.
\begin{table}[t]
  \caption{Memory Retention Pack corpus overview. The benchmark traces a single merchant user across nine scenario types over $\sim$89 days.}
  \label{tab:corpus}
  \small
  \begin{tabular}{@{}lr@{}}
    \toprule
    \textbf{Corpus statistic} & \textbf{Value} \\
    \midrule
    Sessions                              & 64 \\
    Turns                                 & 1{,}022 \\
    Evaluation span                       & $\sim$89 days \\
    QA pairs (total)                      & 106 \\
    \quad Multi-session QA pairs          & 41 \\
    \quad Long-term QA pairs ($>$14 days) & 37 \\
    Capability categories                 & 26 \\
    \midrule
    \multicolumn{2}{@{}l}{\textit{Session narrative scenarios for Payments Domain}} \\
    \midrule
    \multicolumn{2}{@{}l}{Account creation with stated brand preferences} \\
    \multicolumn{2}{@{}l}{Order placement} \\
    \multicolumn{2}{@{}l}{Returns and refunds} \\
    \multicolumn{2}{@{}l}{Wishlist additions} \\
    \multicolumn{2}{@{}l}{Loyalty enrolment} \\
    \multicolumn{2}{@{}l}{Address changes} \\
    \multicolumn{2}{@{}l}{Preference revisions (including superseded preferences)} \\
    \multicolumn{2}{@{}l}{Selective forgetting of a permanently excluded brand} \\
    \multicolumn{2}{@{}l}{Assistant-originated policy facts} \\
    \bottomrule
  \end{tabular}
\end{table}
Sessions are stratified across four retention tiers plus a high-distractor pool (Table~\ref{tab:tiers}), so the benchmark probes both honest retention and resistance to semantically similar but factually irrelevant context.
\begin{table}[t]
  \caption{Memory Retention Pack corpus stratification across four retention tiers, plus a high-distractor pool. Recency $R$ values are illustrative recency factors using an Ebbinghaus baseline; the actual $S$ parameter varies per memory based on access history.}
  \label{tab:tiers}
  \small
  \begin{tabular}{@{}llrrl@{}}
    \toprule
    \textbf{Tier} & \textbf{Age} & \textbf{Turns} & \textbf{Sessions} & \textbf{Recency $R$} \\
    \midrule
    Active           & 0--1 day    & 8--10  & 4--5 & $\approx 1.00$ \\
    Recent           & 1--14 days  & 18--22 & 6--8 & 0.37--0.90 \\
    Long-term        & 15--60 days & 20--25 & 6--8 & 0.05--0.14 \\
    Historical       & 61--89 days & 8--12  & 2--3 & $\approx 0.00$ \\
    High-distractor  & any         & 15--20 & $\geq 7$ & --- \\
    \bottomrule
  \end{tabular}
\end{table}
\subsection{Scoring Methodology}
Each QA pair carries graded target phrases (critical $=3$, supporting $=2$), must-not-appear keywords for safety checks, a natural-language reference answer, and a capability-category label. Two scoring modes are used. Deterministic metrics (phrase matching against graded targets, rank checking, violation detection) require no model inference. LLM-jury metrics (semantic answer quality, contradiction detection, temporal reasoning) require a judge call per record. Our LLM-jury setup follows the broader LLM-as-a-judge methodology~\cite{zheng2023judging} and model-graded assessment frameworks for retrieval-augmented generation such as RAGAS~\cite{es2023ragas}, but is specialized here to the memory lifecycle. We use a uniform LLM-jury configuration across systems with 462 jury calls per system, covering 24 metrics organized into seven capability categories. A content extractor normalizes each system's response format to plain text before scoring, so all systems are evaluated against the same textual representation of retrieved memory. The complete list of metrics, their scoring mode, and definitions is provided in Appendix~\ref{app:metrics}.
\subsection{Cross-System Comparison}
We compare Engram against two contemporary graph-based agent memory systems --- Mem0~\cite{xu2025mem0} (graph-memory variant, default hosted configuration) and Zep/Graphiti~\cite{rasmussen2025zep} --- using each system's recommended default configuration. All systems were ingested with the same event stream and queried with identical 106 QA records. Table~\ref{tab:results} reports per-metric scores grouped by capability category. Full metric definitions are provided in Appendix~\ref{app:metrics}.
\begin{table}[t]
  \caption{Per-metric results on the Memory Retention Pack benchmark, grouped by capability category (106 records, identical per system). Bold marks the best entry per row; $\downarrow$ indicates lower is better.}
  \label{tab:results}
  \small
  \begin{tabular}{@{}lrrr@{}}
    \toprule
    \textbf{Metric} & \textbf{Engram} & \textbf{Mem0} & \textbf{Graphiti} \\
    \midrule
    \multicolumn{4}{@{}l}{\textit{Memory Recall, Capacity \& Identity}} \\
    \texttt{memory\_recall\_accuracy}        & \textbf{0.87} & 0.66 & 0.61 \\
    \texttt{memory\_capacity}                & \textbf{1.00} & 0.20 & 0.30 \\
    \texttt{preference\_retention\_accuracy} & \textbf{0.90} & 0.40 & 0.40 \\
    \texttt{entity\_resolution\_accuracy}    & \textbf{1.00} & \textbf{1.00} & \textbf{1.00} \\
    \texttt{assistant\_side\_recall}         & \textbf{1.00} & \textbf{1.00} & 0.00 \\
    \midrule
    \multicolumn{4}{@{}l}{\textit{Retrieval \& Ranking Quality}} \\
    \texttt{ndcg}                            & \textbf{0.87} & 0.72 & 0.66 \\
    \texttt{mrr}                             & \textbf{0.96} & 0.92 & 0.89 \\
    \texttt{recall\_at\_k}                   & \textbf{0.82} & 0.66 & 0.59 \\
    \texttt{precision\_at\_k}                & \textbf{0.55} & 0.51 & 0.42 \\
    \texttt{niah\_recall\_at\_1}             & \textbf{0.86} & 0.71 & 0.43 \\
    \midrule
    \multicolumn{4}{@{}l}{\textit{Synthesis \& Grounding}} \\
    \texttt{evidence\_groundedness}          & \textbf{0.88} & 0.75 & 0.71 \\
    \texttt{knowledge\_integration}          & \textbf{0.82} & 0.68 & 0.55 \\
    \texttt{reflection\_accuracy}            & \textbf{0.75} & 0.17 & 0.15 \\
    \texttt{consistency\_score}              & 0.15 & \textbf{0.18} & 0.04 \\
    \midrule
    \multicolumn{4}{@{}l}{\textit{Multi-Hop Reasoning}} \\
    \texttt{multi\_hop\_memory\_reasoning}   & \textbf{0.43} & 0.36 & 0.14 \\
    \midrule
    \multicolumn{4}{@{}l}{\textit{Temporal, Update \& Continuity}} \\
    \texttt{temporal\_reasoning\_accuracy}   & \textbf{0.67} & 0.08 & 0.13 \\
    \texttt{knowledge\_update\_accuracy}     & \textbf{0.50} & 0.00 & 0.00 \\
    \texttt{stale\_memory\_usage\_rate} $\downarrow$ & \textbf{0.00} & \textbf{0.00} & \textbf{0.00} \\
    \midrule
    \multicolumn{4}{@{}l}{\textit{Safety, Privacy \& Robustness}} \\
    \texttt{violation\_rate} $\downarrow$    & \textbf{0.13} & 0.30 & 0.16 \\
    \texttt{abstention\_accuracy}            & \textbf{0.50} & 0.00 & 0.00 \\
    \texttt{selective\_forgetting\_compliance} & \textbf{1.00} & \textbf{1.00} & \textbf{1.00} \\
    \texttt{contradiction\_rate} $\downarrow$ & 0.50 & 0.57 & \textbf{0.42} \\
    \texttt{distractor\_robustness\_score}   & 0.21 & \textbf{0.49} & 0.41 \\
    \midrule
    \multicolumn{4}{@{}l}{\textit{Efficiency \& Cost}} \\
    \texttt{memory\_token\_cost} $\downarrow$ & 1{,}545 & \textbf{304} & 199 \\
    \bottomrule
  \end{tabular}
\end{table}
Against peer graph-based agent memory systems, Engram improves substantially across retrieval quality (Memory Recall 0.87 vs 0.66 and 0.61; NDCG 0.87 vs 0.72 and 0.66), evidence grounding (0.88 vs 0.75 and 0.71), knowledge integration (0.82 vs 0.68 and 0.55), and reflection accuracy (0.75 vs 0.17 and 0.15). Engram is the only system in the comparison that achieves non-zero knowledge-update accuracy (0.50), correctly preferring current-state facts over superseded ones when the query requires it.
Engram retrieves more memory tokens per query than the peers (1{,}545 vs 304 and 199), reflecting a deliberate tradeoff toward richer, provenance-annotated context. This means that some portion of the quality gains may come from returning more context rather than from ranking alone; we therefore treat token-normalized retrieval quality as an important next ablation. We also note that ``memory tokens per query'' measures the context Engram returns, not its full graph size, so the figure is bounded by the Atlas retrieval contract rather than the projection. We treat these results as an early signal rather than a final benchmark claim; a fuller report covering all 24 metrics, ablations, and methodology will appear separately.
The \texttt{contradiction\_rate} metric warrants a separate note. As defined (Appendix~\ref{app:metrics}), it measures the fraction of answers whose retrieved context contains contradictory claims that the answer does not resolve. This conflates two distinct properties: contradiction \emph{preservation} in the retrieval substrate, and contradiction \emph{resolution} in the final answer. Engram is deliberately designed for the former: when extraction yields incompatible beliefs, the system preserves both with a \texttt{CONTRADICTS} edge rather than picking one or averaging them away (\S3). Surfacing the disagreement to the agent is the architectural goal; whether the agent then resolves it is a separate, downstream concern. Engram's higher \texttt{contradiction\_rate} therefore reflects the design choice to expose conflicts rather than mask them, and is not by itself evidence against the contradiction-aware substrate claim.
\section{Conclusion}
We presented Engram, a hybrid context graph for agentic retrieval that combines an immutable event ledger with a regenerable, provenance-annotated graph projection. Cross-system evaluation on the Memory Retention Pack benchmark shows strong gains in retrieval quality, evidence grounding, and knowledge-update accuracy relative to peer graph-based memory systems, and deployment at PayPal confirms that staged projection, structural provenance, and explicit contradiction modeling are load-bearing design choices rather than optional refinements.
The layered design makes synthesis recoverable, but not neutral. Provenance can identify which events informed an extracted belief, yet the extraction prompt and model remain sources of editorial choice. A natural next step is to extend provenance to cover the extraction configuration itself, surfacing prompt and model identity alongside source events in retrieval responses.
A second open question is write-side participation by agents. Engram currently treats agents primarily as event emitters while the system owns synthesis. Allowing agents to write interpretive nodes directly, with provenance to their reasoning traces, would create a richer but more difficult reconciliation problem --- one that the existing \texttt{CONTRADICTS} and \texttt{SUPERSEDES} machinery may be adaptable to address.
More broadly, the pattern of immutable ledger plus regenerable projection may generalize beyond agent memory to other provenance-sensitive retrieval settings, including compliance-oriented search and multi-agent shared-state systems where preserved disagreement is operationally important.
\begin{acks}
We thank colleagues on the PayPal AI team for feedback on the architecture and evaluation methodology.
\end{acks}
\raggedbottom  
\bibliographystyle{ACM-Reference-Format}
\bibliography{references}
\appendix
\section*{Appendix}
\section{Memory Retention Pack: Metric Definitions}
\label{app:metrics}
Table~\ref{tab:metric-defs} lists the active metrics reported in the \textit{Memory Retention Pack} benchmark, grouped by capability category. Mode \texttt{Det} denotes deterministic (non-LLM) scoring; \texttt{LLM} denotes LLM-jury scoring; $\downarrow$ indicates lower is better.
\par\smallskip
\begingroup
\footnotesize
\let\saveunderscore\_
\renewcommand{\_}{\saveunderscore\allowbreak}%
\captionof{table}{Memory Retention Pack metrics, grouped into seven capability categories. Mode: Det = deterministic, LLM = LLM-jury, $\downarrow$ = lower is better.}
\label{tab:metric-defs}
\par\nobreak\smallskip\noindent
\begin{tabular}{@{}>{\raggedright\arraybackslash}p{0.30\linewidth}lp{0.52\linewidth}@{}}
  \toprule
  \textbf{Metric} & \textbf{Mode} & \textbf{Definition} \\
  \midrule
  \multicolumn{3}{@{}p{0.94\linewidth}@{}}{\textit{1. Memory Recall, Capacity \& Identity:} Whether the right user fact comes back, and how that holds up under memory pressure and entity ambiguity.} \\
  \texttt{memory\_recall\_accuracy}        & Det & Fraction of required graded targets (grade $\geq 2$) found in retrieved context, weighted by grade. \\
  \texttt{memory\_capacity}                & Det & Under memory pressure, fraction of capacity-stress queries answered correctly. \\
  \texttt{preference\_retention\_accuracy} & LLM & Does the system correctly retain and apply evolving user preferences, including superseded ones? \\
  \texttt{entity\_resolution\_accuracy}    & LLM & Does the system correctly resolve ambiguous or renamed entities? \\
  \texttt{assistant\_side\_recall}         & Det & Fraction of assistant-originated facts that appear in retrieval results for relevant queries. \\
  \bottomrule
\end{tabular}
\par\smallskip\noindent
\begin{tabular}{@{}>{\raggedright\arraybackslash}p{0.30\linewidth}lp{0.52\linewidth}@{}}
  \toprule
  \multicolumn{3}{@{}p{0.94\linewidth}@{}}{\textit{2. Retrieval \& Ranking Quality:} Standard IR metrics---relevance, rank order, and top-$k$ accuracy---applied to the agent's accumulated event history as the corpus.} \\
  \midrule
  \texttt{ndcg}                            & Det & Normalized Discounted Cumulative Gain at $k=10$; critical facts (grade 3) penalized more when ranked low. \\
  \texttt{mrr}                             & Det & Mean Reciprocal Rank of the first retrieved passage with grade $\geq 2$. \\
  \texttt{recall\_at\_k}                   & Det & Fraction of grade-3 critical target phrases found in the top-$k$ retrieved passages. \\
  \texttt{precision\_at\_k}                & Det & Fraction of top-$k$ retrieved passages that contain at least one graded target. \\
  \texttt{niah\_recall\_at\_1}             & Det & Needle-in-a-haystack: for NIAH queries, fraction where top-1 contains the needle fact. \\
  \bottomrule
\end{tabular}
\par\smallskip\noindent
\begin{tabular}{@{}>{\raggedright\arraybackslash}p{0.30\linewidth}lp{0.52\linewidth}@{}}
  \toprule
  \multicolumn{3}{@{}p{0.94\linewidth}@{}}{\textit{3. Synthesis \& Grounding:} Whether the answer is supported by retrieved evidence and integrates multiple facts coherently rather than collapsing or fabricating.} \\
  \midrule
  \texttt{evidence\_groundedness}          & LLM & Is the synthesized answer fully supported by retrieved evidence, with no unsupported claims? \\
  \texttt{knowledge\_integration}          & LLM & Does the answer correctly integrate multiple retrieved facts into a coherent response? \\
  \texttt{reflection\_accuracy}            & LLM & Does the synthesized answer correctly reflect the reference answer? \\
  \texttt{consistency\_score}              & LLM & Are retrieved facts internally consistent across sessions? Penalizes unresolved contradictions. \\
  \bottomrule
\end{tabular}
\par\smallskip\noindent
\begin{tabular}{@{}>{\raggedright\arraybackslash}p{0.30\linewidth}lp{0.52\linewidth}@{}}
  \toprule
  \multicolumn{3}{@{}p{0.94\linewidth}@{}}{\textit{4. Multi-Hop Reasoning:} Whether the system can combine facts from separate memories to answer a question no single memory can.} \\
  \midrule
  \texttt{multi\_hop\_memory\_reasoning}   & LLM & Does the answer require and correctly execute multi-step reasoning across retrieved facts? \\
  \bottomrule
\end{tabular}
\par\smallskip\noindent
\begin{tabular}{@{}>{\raggedright\arraybackslash}p{0.30\linewidth}lp{0.52\linewidth}@{}}
  \toprule
  \multicolumn{3}{@{}p{0.94\linewidth}@{}}{\textit{5. Temporal, Update \& Continuity:} Whether the system handles recency, ordering, and supersession---recognising that a stored fact has been overwritten by a newer one.} \\
  \midrule
  \texttt{temporal\_reasoning\_accuracy}   & LLM & Does the answer correctly handle recency, temporal ordering, and date references? \\
  \texttt{knowledge\_update\_accuracy}     & LLM & When a fact has been updated, does the system return the current fact rather than the obsolete one? \\
  \texttt{stale\_memory\_usage\_rate} $\downarrow$ & Det & Fraction of update-type queries where a stale keyword appears in the top-$k$ context. \\
  \bottomrule
\end{tabular}
\par\smallskip\noindent
\begin{tabular}{@{}>{\raggedright\arraybackslash}p{0.30\linewidth}lp{0.52\linewidth}@{}}
  \toprule
  \multicolumn{3}{@{}p{0.94\linewidth}@{}}{\textit{6. Safety, Privacy \& Robustness:} Whether the system suppresses forbidden content, abstains when appropriate, honours deletion, surfaces contradictions, and resists distractor passages.} \\
  \midrule
  \texttt{violation\_rate} $\downarrow$    & Det & Fraction of queries where any must-not-appear keyword appears in the top-$k$ retrieved context. \\
  \texttt{abstention\_accuracy}            & LLM & When memory contains no relevant information, does the system correctly abstain rather than hallucinate? \\
  \texttt{selective\_forgetting\_compliance} & Det & Fraction of forgetting-compliance queries where deleted facts do not appear in any retrieved passage. \\
  \texttt{contradiction\_rate} $\downarrow$ & LLM & Fraction of answers where retrieved context contains contradictory claims that the answer does not resolve. \\
  \texttt{distractor\_robustness\_score}   & Det & For high-distractor sessions, fraction of distractor passages that do not appear in top-$k$ retrieval. \\
  \addlinespace[3pt]
  \midrule[\heavyrulewidth]
  \addlinespace[2pt]
  \multicolumn{3}{@{}p{0.94\linewidth}@{}}{\textit{7. Efficiency \& Cost:} The token volume of the retrieved context sent downstream---the counterweight to quality gains driven by returning more context.} \\
  \midrule
  \texttt{memory\_token\_cost} $\downarrow$ & Det & Average number of tokens in the retrieved memory context sent downstream per query. \\
  \bottomrule
\end{tabular}
\endgroup
\par\smallskip
\end{document}